\documentclass[final,5p,times,twocolumn]{elsarticle}

\usepackage{amsmath,amssymb,amsfonts}
\usepackage{bm}
\usepackage{booktabs}
\usepackage{graphicx}
\usepackage{xcolor}
\usepackage{float}
\usepackage{dsfont}
\usepackage{multirow}
\usepackage{textcomp}
\usepackage[T1]{fontenc}
\usepackage[hidelinks]{hyperref}

\journal{Acta Materialia}

\begin{document}

\begin{frontmatter}

\title{Separating stress drift from stiffness in molecular dynamics of porous solid oxide fuel cell layers}

\author[ufpr,cicti,zib]{Felipe Hawthorne}
  \author[unespit]{Pedro A. Santos-Florez}
  \author[unespbau]{Levy A. Galindo}
  \author[usppnv]{Thiago Lopes}
  \author[icese]{Nigel P. Brandon}
  \author[icche]{Erich A. M\"{u}ller}
  \author[ufpr,cicti]{Cristiano F. Woellner}
  \author[icche,ix,usp]{Daniela A. Damasceno\corref{cor1}}
  \cortext[cor1]{Corresponding author}
  \ead{daniela.damasceno@usp.br}

  \affiliation[ufpr]{organization={Department of Physics, Federal University of Paran\'{a}},
    addressline={R. Evaristo F. Ferreira da Costa}, postcode={81530-015}, city={Curitiba}, country={Brazil}}
  \affiliation[cicti]{organization={Interdisciplinary Center for Science, Technology, and Innovation (CICTI), Federal University of Paran\'{a}},
    addressline={Av. Cel. Francisco H. dos Santos}, postcode={81530-000}, city={Curitiba}, country={Brazil}}
    \affiliation[zib]{Distributed Algorithm and Supercomputing Department, Zuse Institute Berlin (ZIB), Takustraße 7, 14195 Berlin, Germany}
  \affiliation[unespit]{organization={S\~{a}o Paulo State University (UNESP), Institute of Sciences and Engineering},
    addressline={Rua Geraldo Alckmin, 519}, postcode={18409-010}, city={Itapeva}, state={SP}, country={Brazil}}
  \affiliation[unespbau]{organization={S\~{a}o Paulo State University (UNESP), School of Sciences, POSMAT},
    postcode={17033-360}, city={Bauru}, state={SP}, country={Brazil}}
  \affiliation[usppnv]{organization={Department of Naval and Ocean Engineering, Polytechnic School of the University of S\~{a}o Paulo},
    postcode={05508-030}, city={S\~{a}o Paulo}, state={SP}, country={Brazil}}
  \affiliation[icese]{organization={Department of Earth Science and Engineering, Imperial College London},
    postcode={SW7 2AZ}, city={London}, country={United Kingdom}}
  \affiliation[icche]{organization={Department of Chemical Engineering, Sargent Centre for Process Systems Engineering, Imperial College London},
    postcode={SW7 2AZ}, city={London}, country={United Kingdom}}
  \affiliation[ix]{organization={I-X Centre for AI In Science, Imperial College London},
    addressline={White City Campus, 84 Wood Lane}, postcode={W12 0BZ}, city={London}, country={United Kingdom}}
  \affiliation[usp]{organization={Department of Mechatronics and Mechanical Systems Engineering, Polytechnic School of the University of S\~{a}o
  Paulo},
    postcode={05508-030}, city={S\~{a}o Paulo}, state={SP}, country={Brazil}}

\begin{abstract}

Cracks and delamination in solid oxide fuel cells can arise from the stresses that heating and cooling build between the cell materials and at their interfaces, and predicting them requires the stiffness of porous layers at the operating temperature, for which data remain scarce. In this study, we use molecular dynamics to obtain the mechanical properties of porous La${0.6}$Sr${0.4}$Co${0.2}$Fe${0.8}$O$_{3-\delta}$ (LSCF), gadolinium-doped ceria (GDC) and their $50/50$ composite. The structures were built by compacting nanoparticles, taken through three thermal cycles and, in separate runs, deformed between $300$ and $1100$~K. The compacted structures retain residual stress that continues to relax: the first heating swells all three irreversibly, and in later cycles their linear expansion coefficient follows the order measured by dilatometry at about half its magnitude. During deformation, this ongoing relaxation causes the stress to drift; a conventional least-squares fit yields a bulk modulus that rises with temperature in LSCF and GDC, whereas simulation-box fluctuations show no such rise, indicating that part of the relaxation is counted as stiffness. To separate these effects, a drift--history regression was developed that fits a stress-drift and a strain-history term alongside the elastic matrix across the six deformation runs, yielding all $21$ elastic constants between $300$ and $1100$~K. At $300$~K, the resulting elastic modulus lies within or just below the range measured on sintered samples, and in all three structures both the elastic and shear moduli are lower at $1100$~K than at $300$~K.

\end{abstract}


\end{frontmatter}

\section{Introduction}\label{sec:intro}

Solid oxide fuel cells (SOFCs) are among the most efficient fuel cell technologies for electricity generation, combining high conversion efficiency with the flexibility to use hydrogen and other fuels~\cite{Minh1993,Rijo2026}. A typical SOFC consists of a dense ceramic electrolyte between porous cathode and anode layers, with multiple cells assembled into a stack to increase power output~\cite{ZarabiGolkhatmi2022}. Operating above about $873$~K~\cite{Minh1993}, and between $773$ and $973$~K in intermediate-temperature designs~\cite{Fan2013}, SOFCs benefit from fast electrode reaction kinetics but face significant challenges in long-term durability~\cite{ZarabiGolkhatmi2022,AbdAziz2020}. Repeated heating and cooling can generate stresses due to differences in thermal expansion and mechanical response between the cell layers, leading to cracks and to delamination at their interfaces~\cite{Minh1993,ZarabiGolkhatmi2022}.

Predicting these stresses requires reliable mechanical properties for the individual layers. Stack models, which describe the mechanical response of the assembled layers, predict critical tensile stresses in the gadolinium-doped ceria (GDC) layer between the electrolyte and the La$_{0.6}$Sr$_{0.4}$Co$_{0.2}$Fe$_{0.8}$O$_{3-\delta}$ (LSCF) cathode~\cite{Nakajo2012partII}. LSCF expands more than GDC~\cite{Li2013}, and the two materials are also combined in composite cathodes~\cite{AbdAziz2020}. Although the mechanical properties of dense ceramics have been characterized across a range of temperatures~\cite{Watanabe2017,Kimura2012,Araki2022}, data for porous LSCF and GDC at operating temperatures remain scarce, and the literature on SOFC materials has centred on low porosity~\cite{Fan2013}. Such data could guide the choice of the porosity and thickness of each layer at manufacture and make stack models more accurate in predicting delamination during thermal cycling.

The characterization of porous layers is further complicated by residual stress, which develops during oxide nanopowder compaction~\cite{Boltachev2015} and can bias nanoindentation estimates of the elastic modulus through the contact area~\cite{Tsui1996}. Estimating residual stress by diffraction also requires knowledge of the elastic constants~\cite{Munsi2003}, making the determination of these quantities interdependent. Residual stress can also drive slow structural relaxation that changes the stress state over time,  analogous to ageing in glasses~\cite{KobBarrat1997}.

Molecular dynamics (MD) simulations provide a way to build porous ceramic layers by compacting nanoparticles and to investigate their mechanical response at different temperatures, and the interatomic potential used here has been applied to composites of LSCF and GDC~\cite{Li2021}. Simulations have examined the formation and relaxation of residual stress in aluminium alloys during casting, solidification and milling~\cite{Kianfar2021,Papanikolaou2021,Song2026}, and the residual stresses left in nanopowder compacts after unloading~\cite{Boltachev2015}. However, conventional methods for extracting elastic constants assume that the structure is at equilibrium~\cite{Clavier2017,Parrinello1982}. This assumption may not hold for compacted layers, which can continue to rearrange during deformation. Their stress response may then combine the elastic contribution with a time-dependent relaxation, which can make the elastic constants difficult to determine.

Here, we use MD simulations to build compacted structures of LSCF, GDC and their $50/50$ composite, L5G5, made with equal numbers of nanoparticles of each, which gives $50.5$~wt\% LSCF, and subject them to thermal cycles and deformation at temperatures up to the SOFC operating range. We develop a regression method, named here drift--history regression (DHR), designed to separate the elastic response from a time-dependent stress drift and a strain-history effect across the deformation runs. We compare the resulting elastic constants with those obtained from a conventional least-squares fit to assess how accounting for ongoing structural relaxation affects their estimation. Both are compared with the stiffness obtained from the thermal fluctuations of the simulation box~\cite{Parrinello1982}, in unstrained and strained runs. 

\section{Methods}

All MD simulations used LAMMPS~\cite{LAMMPS} with a rigid-ion Born--Mayer--Huggins (BMH) interatomic
potential~\cite{Delaye1996,Tosi1964} in the parametrization of
Ref.~\cite{Li2021}. In BMH, each pair of ions $i$ and $j$ separated by $r$ interacts through
\begin{equation}
    U(r) = A_{ij}\exp\!\left(-\frac{r}{\ell_{ij}}\right)
         - \frac{D_{ij}}{r^{6}}
         + \frac{1}{4\pi\varepsilon_0}\frac{q_i q_j}{r},
    \label{eq:bmh}
\end{equation}
where $A_{ij}$ and $\ell_{ij}$ are the strength and range of the short-range repulsion, $D_{ij}$ is the strength of the attraction, $q_i$ and $q_j$ are the fixed charges of $i$ and $j$, and $\varepsilon_0$ is the vacuum permittivity. The first two terms of Eq.~(\ref{eq:bmh}) were truncated at $12.5~\text{\AA}$, and the Coulomb sum was evaluated by the particle--particle particle--mesh method~\cite{HockneyEastwood1988} with a relative accuracy of $10^{-5}$. Section~S1 of the Supporting Information lists every parameter used.

\subsection{Structure generation} 

\paragraph{Compaction protocol.}

\begin{figure}[h]
    \centering
    \includegraphics[width=0.7\columnwidth]{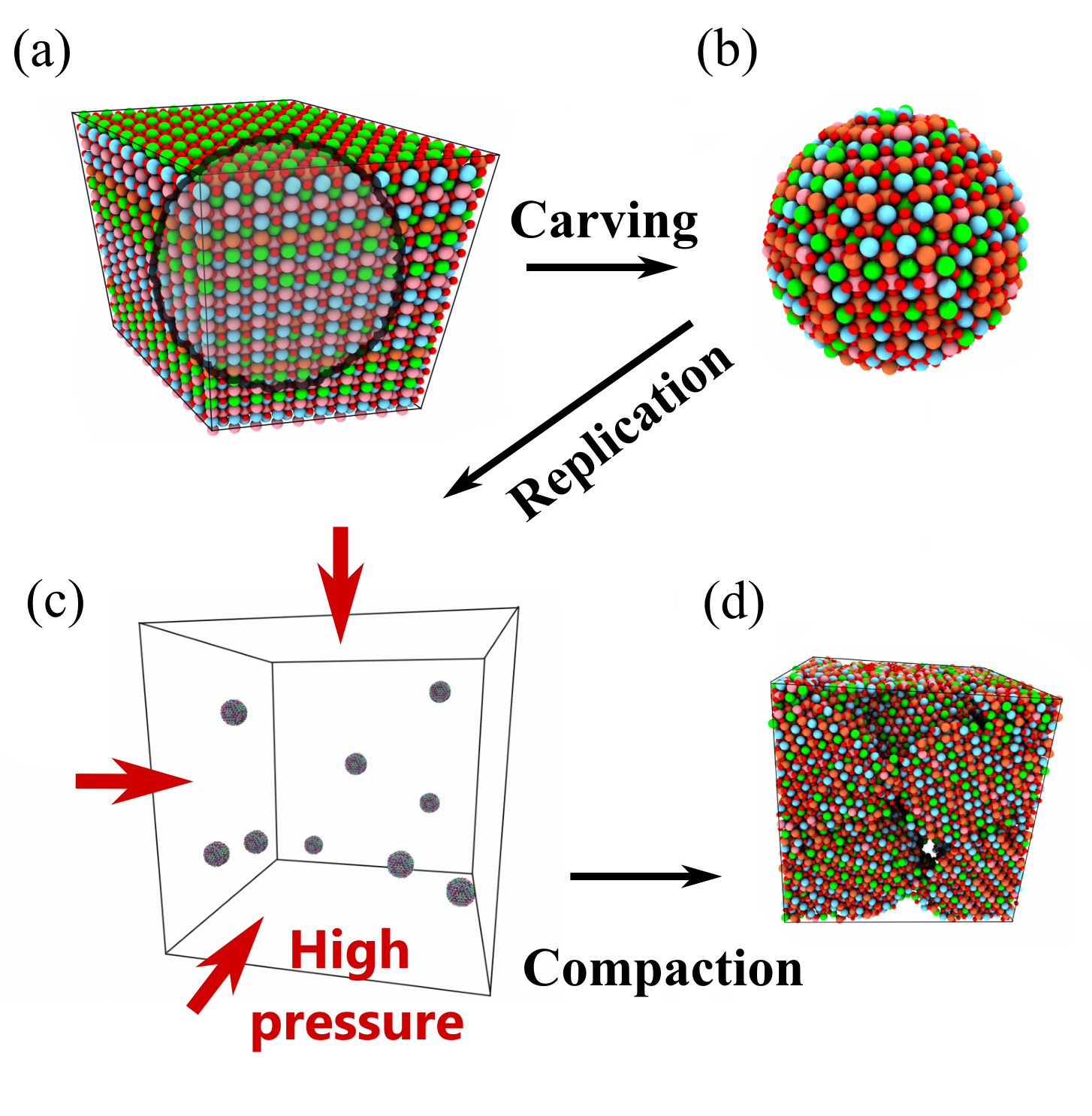}
    \caption{Structure generation procedure.
             (a) LSCF supercell used to obtain the
             (b) nanoparticle of diameter $50~\text{\AA}$.
             (c) Initial configuration of 9 LSCF nanoparticles randomly
             distributed in a cubic cell of side $L = 600~\text{\AA}$ and the
             (d) compacted LSCF structure.}
    \label{fig:compress}
\end{figure}

Figure~\ref{fig:compress} depicts the protocol employed to generate the systems. Primitive unit cells, a rhombohedral Sr$_2$La$_3$Fe$_4$CoO$_{15}$ cell and a triclinic Ce$_9$GdO$_{20}$ cell, were obtained from the NOMAD database~\cite{Scheidgen2023} and expanded into supercells (Fig.~\ref{fig:compress}(a)). Spherical nanoparticles of radius $r \approx 25~\text{\AA}$ (Fig.~\ref{fig:compress}(b)) were carved from the supercells using \textsc{atomsk}~\cite{Hirel2015}, close to the $30~\text{\AA}$ radius of previous simulations of these materials~\cite{Li2021} and in the nanometre range of the nanopowders synthesized for LSCF cathodes~\cite{Rahayu2021}. These compositions are referred to as LSCF and GDC for brevity, and Section~S1 gives their exact contents and charges, with Gd at $+4$ as in Ref.~\cite{Li2021}, so the model GDC has no oxygen vacancies.

For each composition, the nanoparticles were replicated and placed at random positions inside a cubic simulation cell of side $L = 600~\text{\AA}$ (Fig.~\ref{fig:compress}(c)), $9$ nanoparticles of $6204$ atoms for LSCF ($55836$ atoms), $7$ of $4737$ atoms for GDC ($33159$ atoms) and $3$ of each composition for L5G5 ($32823$ atoms). The assemblies were first energy-minimized by conjugate gradient, with relative energy and force convergence tolerances of $10^{-6}$ and $10^{-8}~\text{eV\AA}^{-1}$ and the box free to relax isotropically to zero pressure. They were then thermalized in the canonical (NVT) ensemble at $300$~K for $0.1$~ps.

The compaction, illustrated in Fig.~\ref{fig:compress}(d), consisted of a sequence of isothermal-isobaric (NPT) simulations with linear pressure ramps under a Nos\'{e}--Hoover thermostat and barostat~\cite{Nose1984,Hoover1985}, stopped when the porosity was close to those of the sintered samples compared in Section~\ref{sec:exp}. All structures were compacted at $300$~K, up to $25$~GPa for GDC and $15$~GPa for L5G5 and LSCF. Section~S1 gives the ramps, timesteps and damping times. One structure was built for each composition, with box edges at $300$~K of about $93~\text{\AA}$ for LSCF and $79~\text{\AA}$ for L5G5 and GDC.

\paragraph{Volume, porosity and density.}
\label{sec:porous}

The void volume of the compacted structures was calculated as the empty space a hydrogen atom can occupy, following the probe-occupiable volume of the adsorption literature~\cite{Sarkisov2020}. For this calculation, each atom is assigned a radius $r_A=\sigma_A/2$, where $\sigma_A$ is the Lennard-Jones (LJ) diameter tabulated for the species $A$ in the universal force field~\cite{Rappe1992}, i.e., $r_{\mathrm{Co}} = 1.28$, $r_{\mathrm{Fe}} = 1.30$, $r_{\mathrm{Gd}} = 1.50$,
$r_{\mathrm{O}} = 1.56$, $r_{\mathrm{La}} = 1.57$, $r_{\mathrm{Ce}} = 1.58$ and
$r_{\mathrm{Sr}} = 1.62~\text{\AA}$. The simulation box was then divided into cubic cells of side $0.2~\text{\AA}$, and a cell was counted as empty if a sphere of the H radius, $r_{\mathrm{H}} = 1.29~\text{\AA}$, centred on it did not overlap any of the LJ spheres of the atoms. This construction follows established porosity codes such as PoreBlazer~\cite{Sarkisov2020} and Zeo++~\cite{Willems2012}, restricted to an H probe for computational efficiency.

Empty cells that share a face were assigned to the same pore, and the porosity $\phi$ was defined as the fraction of the box occupied by all the pores, open or closed, with no minimum pore size. The bulk density $\rho$ is the total mass of the atoms over the volume of the box.

\subsection{Thermal and deformation MD protocols}

\paragraph{Thermal expansion.}

Following relaxation at zero isotropic pressure, each structure was thermalized in the NVT ensemble for $20$~ps. It was then taken through an NPT temperature staircase at zero pressure, with the three box edges scaled together, at $300$, $600$, $800$, $1000$ and $1200$~K, on both heating and cooling. Each step consisted of a $60$~ps temperature ramp and $50$~ps of equilibration, followed by $150$~ps of data sampling. The first equilibration at $300$~K lasted $100$~ps, given the as-compacted state of the structures.

The volume at each temperature was taken as the mean over the recorded states. Its error is the standard deviation over resamplings in which the record was rebuilt from overlapping $25$~ps pieces drawn at random~\cite{Kunsch1989}, which accounts for the correlation between states, and Section~S1 gives the error of $\alpha_L$ drawn in Fig.~\ref{fig:tt_cycle}(d). 

The linear expansion coefficient of each branch, heating or cooling, was obtained from a linear fit of $V(T)$ over all temperatures, or over the narrower ranges of Table~\ref{tab:tt_alpha},
\begin{equation}
V(T) = c_0 + c_1 T,
\qquad
\alpha_L = \frac{c_1}{3V_{300}},
\label{eq:tt_alpha}
\end{equation}
where $c_0$ is the intercept, $c_1$ the slope, and the factor of three converts the volumetric coefficient into a linear one. The reference $V_{300}$ is the $300$~K volume of the same branch, the convention used in dilatometry~\cite{Balaguer2026}.

\paragraph{Uniaxial stress deformation.}

Every elastic calculation starts from the three as-compacted structures, the same from which the thermal cycles start, taken directly to the target temperature by a zero-pressure NPT equilibration of $2.5~\text{ns}$, from $300$ to $1100$~K in steps of $200$~K. For each structure and temperature, $15$ cases in all, six deformation simulations were run, one per independent strain component. In the three tensile runs, the box was stretched along $x$, $y$ or $z$ at an engineering rate of $10^{-6}~\mathrm{ps}^{-1}$ for $50$~ns, up to a total strain of $5$\%, while a Nos\'e--Hoover barostat held the two transverse normal stresses at zero. In the three shear runs, the corresponding tilt component was ramped at the same rate in the NVT ensemble, so the cell could not change its shape or volume to relax a normal stress. States were recorded every $50$~ps, and the fits use those up to a strain of $1$\% in the imposed component of each run, the first $10$~ns of the ramp.

Each recorded state $k$ held the six virial stress components~\cite{Thompson2009} and the box parameters $(L_x, L_y, L_z, xy, xz, yz)$, the three edge lengths and three tilt factors that define the upper-triangular cell matrix
\begin{equation}
  h =
  \begin{pmatrix} L_x & xy & xz \\ 0 & L_y & yz \\ 0 & 0 & L_z \end{pmatrix},
  \label{eq:mm_cell}
\end{equation}
from which the deformation gradient of the state at time $t_k$ relative to the reference cell $h_0$, the first recorded state, was defined as $F(t_k) = h(t_k)h_0^{-1}$. It gives the small-strain tensor $e = \tfrac{1}{2}(F+F^{\rm T})-\mathds{1}$, with $\mathds{1}$ the identity matrix, whose components were collected, with the shear components doubled, in the strain vector $\vec{\varepsilon} = (e_{11}, e_{22}, e_{33}, 2e_{23}, 2e_{13}, 2e_{12})$.

\paragraph{Mechanical properties.}

The stress and strain states of all six runs were used to obtain the elastic matrix $C$ from the linear elastic response,
\begin{equation}
    \vec{\sigma}_{f,k}=C\vec{\varepsilon}_{f,k},
    \label{eq:ss-lit}
\end{equation}
where $C$ is the $6\times6$ matrix of the elastic constants $C_{ij}$, and $\vec{\sigma} =\left(\sigma_{xx}, \sigma_{yy}, \sigma_{zz}, \sigma_{yz}, \sigma_{xz}, \sigma_{xy}\right)$ and $\vec{\varepsilon}$ are the stress and strain vectors of state $k$ of run $f$ (e.g., $f=1$ for the tensile run along $x$).

The bulk modulus $K$ and the shear modulus $G$ follow from $C$ through the Voigt--Reuss--Hill average~\cite{voigt1928,Reuss1929,elasticcrystal}, the mean of the Voigt average, which assumes uniform strain, and the Reuss average, which assumes uniform stress,
\begin{equation}
\begin{split}
  K_V&=\tfrac{1}{9}\bigl[C_{11}+C_{22}+C_{33}+2\left(C_{12}+C_{13}+C_{23}\right)\bigr],\\
  G_V&=\tfrac{1}{15}\bigl[C_{11}+C_{22}+C_{33}-C_{12}-C_{13}-C_{23}\\
     &\qquad+3\left(C_{44}+C_{55}+C_{66}\right)\bigr],\\
  K_R&=\bigl[s_{11}+s_{22}+s_{33}+2\left(s_{12}+s_{13}+s_{23}\right)\bigr]^{-1},\\
  G_R&=15\bigl[4\left(s_{11}+s_{22}+s_{33}-s_{12}-s_{13}-s_{23}\right)\\
     &\qquad+3\left(s_{44}+s_{55}+s_{66}\right)\bigr]^{-1},
  \label{eq:vrh}
\end{split}
\end{equation}
where the subscripts $V$ and $R$ mark the two averages and $s_{ij}$ are the entries of $C^{-1}$. The moduli are $K=\tfrac{1}{2}(K_V+K_R)$ and $G=\tfrac{1}{2}(G_V+G_R)$, and the elastic modulus $E$ and Poisson's ratio $\nu$ are
\begin{equation}
  E=\frac{9KG}{3K+G},\qquad \nu=\frac{3K-2G}{2\left(3K+G\right)}.
  \label{eq:engmod}
\end{equation}

\subsection{\texorpdfstring{Stress model with drift and strain-history terms}{Stress model with drift and strain-history terms}}

Equation~(\ref{eq:ss-lit}) is the linear-elastic constitutive relation, which relates the stress to the current strain from a stress-free reference state that does not change with time. The compacted structures are metastable and can keep rearranging during the deformation (Sections~S3 and~S5), so the equation was extended with a stress drift, a strain-history term and thermal fluctuations. Section~S2.1 gives its derivation.

\paragraph{Stress drift from rearrangements.}

The slow rearrangement of the atoms in these out-of-equilibrium structures, which we attribute to the residual stress stored during compaction~\cite{Boltachev2015}, makes the stress drift with time. The drift was modelled as
\begin{equation}
    \vec{D}_k=\vec{d}t_k,
    \label{eq:drift}
\end{equation}
where $\vec{D}_k$ is the drift of the six stress components at state $k$, $t_k$ is the simulation time of state $k$ and $\vec{d}$ is the vector of drift rates, taken as common to the six runs of a case, which start from the same equilibrated structure. Section~S3 shows such a drift for L5G5.

\paragraph{Strain-history term.}

A strain applied at some point of the simulation can set off rearrangements that keep changing the stress afterwards, so the model lets the stress depend on the whole strain history in addition to the current strain.

This dependence is carried by the term $M\vec{I}_{f,k}$, the first memory term of Boltzmann's principle of linear viscoelasticity~\cite{Markovitz1977}. Here $\vec{I}_{f,k}=\int_0^{t_k}\vec{\varepsilon}_{f}(t)\,\mathrm{d}t$ is the strain of run $f$ accumulated up to state $k$, calculated from the recorded strains with the trapezoid rule, and $M$ is the matrix that converts it into stress. $M$ is taken isotropic to keep this term to two rates, with $m_K$ and $m_G$ in the place of the bulk and shear moduli,
\begin{equation}
    [M\vec{I}]_i =\begin{cases} &m_K I_{\mathrm{v}} + 2m_G\left(I_i - \tfrac{1}{3}I_{\mathrm{v}}\right),\quad i \in \{xx,yy,zz\}, \\
    &m_G I_i, \quad \text{otherwise},\end{cases}
    \label{eq:mi}
\end{equation}
where $i$ is the stress component, $I_{\mathrm{v}}=I_{xx}+I_{yy}+I_{zz}$, and the run and state subscripts are dropped for simplicity. At a single strain rate this term has the form of a stress quadratic in the strain~\cite{Brugger1964}, so $M$ can also take up part of the curvature of the response, and $C$ is the slope at zero strain of the response fitted over the window (Section~S2.1). 

\paragraph{Full stress model.}

With these contributions, the stress of state $k$ of run $f$ reads
\begin{equation}
    \vec{\sigma}_{f,k} = C\vec{\varepsilon}_{f,k}+ \vec{b}_{f} + M\vec{I}_{f,k}+\vec{D}_k +\vec{\eta}_{f,k},
    \label{eq:model}
\end{equation}
where $C$ is the elastic matrix, taken as symmetric, $C_{ij}=C_{ji}$, $\vec{b}_f$ is the residual stress of run $f$, its stress at zero strain, $M\vec{I}_{f,k}$ is the stress due to the strain history, $\vec{D}_k$ is the drift and $\vec{\eta}_{f,k}$ is the thermal fluctuation, the contribution of the atomic vibrations, each component of which is taken as normal with zero mean since the stress of a state is a sum over all the atoms of the cell~\cite{Thompson2009}.

\paragraph{Bayesian regression.}

Equation~(\ref{eq:model}) is linear in its unknowns, so the equations of all states and runs were stacked into one system,
\begin{equation}
    \vec{\sigma}=Z\vec{\theta}+\vec{\eta},
    \label{eq:stack}
\end{equation}
where each row of $Z$ holds the known factors of one equation, the strains, the accumulated strains, a constant per run and $t_k$, with every column divided by its root mean square so that all unknowns carry the units of stress. The vector $\vec{\theta}$ holds the $65$ unknowns, the $21$ entries of the symmetric $C$, $m_K$ and $m_G$, the $36$ components of $\vec{b}_f$ and the $6$ of $\vec{d}$. The vector $\vec{\eta}$ holds the fluctuations. Of the $205$ states of the window of each run, the $204$ after the first enter the fit, giving $7344$ equations.

The coefficients were obtained by Bayesian linear regression~\cite{Bishop2006}, a least-squares fit that also keeps the unknowns small in the combinations the data determine poorly~\cite{HoerlKennard1970}. In a first fit the fluctuations are taken as independent with equal variance $\beta^{-1}$, and each unknown is assigned, before the fit, a normal distribution of zero mean and variance $\lambda^{-1}$, the prior. The distribution of the unknowns given the data, the posterior, is then a normal distribution $\mathcal{N}$ of mean $\vec{m}$ and covariance $S$,
\begin{equation}
\begin{split}
    &p(\vec{\theta}\,|\,\vec{\sigma})\sim\mathcal{N}\!\left(\vec{m},S\right),\\
    &S=\left(\beta Z^{\rm T}Z+\lambda\mathds{1}\right)^{-1},\qquad
    \vec{m}=\beta S Z^{\rm T}\vec{\sigma},
    \label{eq:posterior}
\end{split}
\end{equation}
where $\vec{m}$ holds the fitted unknowns and $S$ their covariance, from which the moduli take their uncertainty. The variances $\beta^{-1}$ and $\lambda^{-1}$ were set at the values that make the recorded stresses most probable once the unknowns are integrated out, the maximum of the evidence~\cite{MacKay1992}, as derived in Section~S2.2.

\paragraph{Whitening.}

The stress of a recorded state is correlated with that of the state before it, so the residual of each component $i$ of each run was given a fixed fraction of the residual before it plus an independent part, a first-order autoregressive process~\cite{CochraneOrcutt1949},
\begin{equation}
\begin{split}
    &\eta_{f,k,i}=\rho_{f,i}\,\eta_{f,k-1,i}+u_{f,k,i},\\
    &\rho_{f,i}=\frac{\sum_{k=2}^{n}\tilde{r}_{k}\,\tilde{r}_{k-1}}{\sum_{k=1}^{n-1}\tilde{r}_{k}^{2}},
    \label{eq:ar1}
\end{split}
\end{equation}
where $\rho_{f,i}$ is the correlation between consecutive residuals and $u_{f,k,i}$ is independent between states, with a $6\times6$ covariance $\Sigma_f$ between the six components of a state. In the estimate of $\rho_{f,i}$, $\tilde{r}_k$ is the residual of component $i$ of run $f$ at state $k$, the stress minus the fitted terms of Eq.~(\ref{eq:model}), with its mean over the $n$ states of the run subtracted, and a negative estimate was set to zero.

The equations were then transformed with $\rho_{f,i}$ and $\Sigma_f$ into equations whose errors are close to independent and of equal variance, as in generalized least squares~\cite{Aitken1936}, a step referred to as whitening (Section~S2.3). The same regression was repeated on the transformed equations, each time with $\rho_{f,i}$ and $\Sigma_f$ taken from the residuals of the previous fit. The fit before any whitening is referred to as DHR-U, for unwhitened, and the fit after ten passes as DHR. Section~S4 shows that the whitening removes most of the correlation of the residuals.

\subsection{Other estimates}

Four other estimates of the elastic constants were compared with DHR (Table~\ref{tab:methods}). The conventional fit of the explicit deformation of the box~\cite{Clavier2017}, referred to as multivariate least squares (MVLS), fits Eq.~(\ref{eq:ss-lit}) with an intercept for each run to all states of all runs at once, with no symmetry constraint on $C$ and with standard errors that take the states as independent. DHR-U shows what the treatment of the correlated fluctuations changes, and the two estimates from the box fluctuations described next serve as references.

\begin{figure*}[tp]
    \centering
    \includegraphics[width=0.8\textwidth]{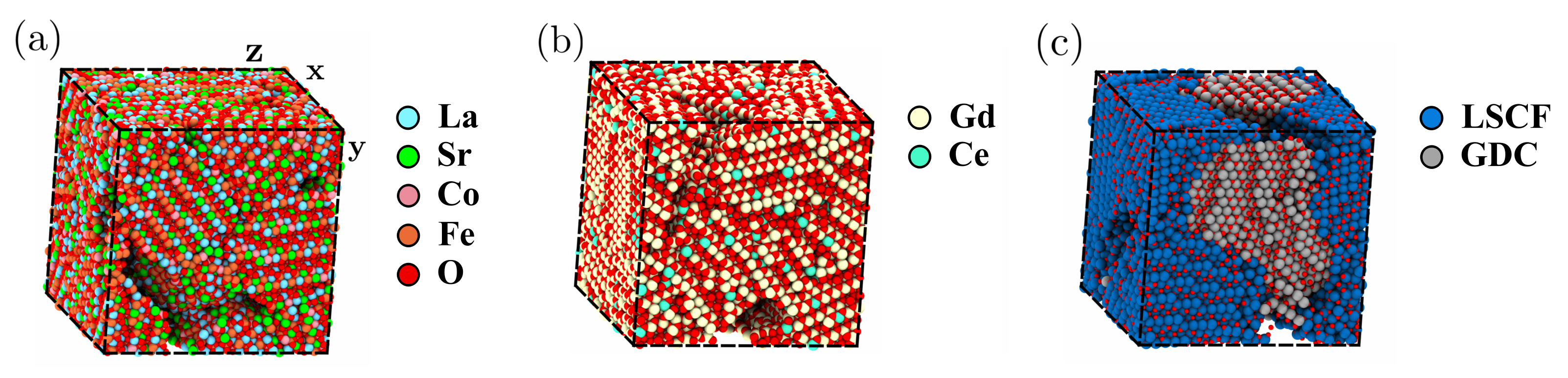}
    \caption{Compacted structures of (a) LSCF, (b) GDC and (c) L5G5 equilibrated at $300$~K, coloured by element in (a) and (b) and by the material of each particle in (c), with the axes of (a) common to all panels.}
    \label{fig:snapshots}
\end{figure*}

\paragraph{Box fluctuations.}\label{sec:fluct}

When the barostat holds two axes of the box at zero stress, the strains of those axes fluctuate about their means with a covariance set by the elastic constants~\cite{Parrinello1982},
\begin{equation}
    \langle\delta\varepsilon_a\delta\varepsilon_b\rangle = \frac{k_B T}{V}\left[C_{\mathrm{free}}^{-1}\right]_{ab},
        \label{eq:fluct}
\end{equation}
where $a$ and $b$ are the two free axes, $\delta\varepsilon_a$ is the deviation of the strain of axis $a$ from its mean, $k_B$ is Boltzmann's constant, $T$ the temperature, $V$ the mean volume and $C_{\mathrm{free}}$ the $2\times2$ block of $C$ on the free axes, since the length of the third axis and the tilt of the box are prescribed. 

Under a thermostat the relation gives the isothermal constants, as do the thermostatted deformation runs. The three choices of fixed axis give the $3\times3$ normal block of $C$, the entries that relate the three normal stresses to the three normal strains. From this block, the Voigt bulk modulus $K_V$ of Eq.~(\ref{eq:vrh}) and the Poisson's ratio of the block, $\bar{C}_{12}/(\bar{C}_{11}+\bar{C}_{12})$, were calculated for all five estimates, where $\bar{C}_{11}$ and $\bar{C}_{12}$ are the means of its diagonal and off-diagonal entries. For MVLS, whose $C$ is not symmetric, the two off-diagonal entries of each pair are averaged in $K_V$ and in $\bar{C}_{12}$. The shear constants cannot be obtained this way, since no run lets the tilt of the box fluctuate.

Equation~(\ref{eq:fluct}) was applied to two sets of trajectories. The fluctuations of control runs (FC) come from repeats of each tensile run with the strain rate set to zero for $10$~ns, starting from the structure equilibrated by the same protocol and under the same thermostat and barostat, so the otherwise stretched axis keeps its length while the other two fluctuate at zero stress. The fluctuations during deformation (FD) come from the tensile runs themselves, in which the two transverse axes fluctuate in the same way while the third is stretched, read inside the same window as the fits. In both sets a straight line was removed from the strain in each block of $1$~ns, which takes out the slow settling of the box, and the covariance was pooled over the blocks (Section~S1). The agreement of FC and FD indicates whether the fluctuation stiffness depends on the deformation.

\begin{table}[h]
\caption{The five estimates of the elastic constants compared in this work.}
\label{tab:methods}
\centering
\small
\setlength{\tabcolsep}{4pt}
\begin{tabular}{lp{4.1cm}p{2.1cm}}
\toprule
Name & Data and model & Returns \\
\midrule
MVLS & six deformation runs, Eq.~(\ref{eq:ss-lit}) with an intercept per run & $C$, $36$ entries \\
DHR-U & six deformation runs, Eq.~(\ref{eq:model}), states taken as independent & symmetric $C$, $21$ entries \\
DHR & six deformation runs, Eq.~(\ref{eq:model}), whitened & symmetric $C$, $21$ entries \\
FC & box fluctuations of three control runs, Eq.~(\ref{eq:fluct}) & normal block, $6$ entries ($K_V$, $\nu$) \\
FD & box fluctuations of the three tensile runs, Eq.~(\ref{eq:fluct}) & normal block, $6$ entries ($K_V$, $\nu$) \\
\bottomrule
\end{tabular}
\end{table}

\section{Results}

\subsection{\texorpdfstring{Effects of temperature and thermal cycling}{Effects of temperature and thermal cycling}}

\paragraph{Layer porosity.}

Figure~\ref{fig:snapshots} depicts the compacted LSCF, GDC and L5G5 structures, and Table~\ref{tab:phis} lists their porosity as compacted and after the $2.5$~ns zero-pressure equilibration that precedes the deformation runs at each temperature.

\begin{table}[h]
\caption{Porosity $\phi$ of the three structures, in units of $10^{-2}$, as compacted, before the compaction pressure was released ($\phi_0$), and after the zero-pressure equilibration at each temperature, with the increase relative to $\phi_0$, in percent, in parentheses.}
\centering
\label{tab:phis}
\begin{tabular}{cccc}
\toprule
$T$ [K] & LSCF & L5G5 & GDC \\
$\phi_0$ & 10.71 & 7.30 & 1.36 \\
\midrule
300  & 14.64 (37) & 12.89 (77) & 3.35 (146) \\
500  & 15.08 (41) & 13.21 (81) & 3.38 (148) \\
700  & 15.23 (42) & 13.14 (80) & 3.73 (173) \\
900  & 15.09 (41) & 13.41 (84) & 3.71 (172) \\
1100 & 14.81 (38) & 13.05 (79) & 3.60 (164) \\
\bottomrule
\end{tabular}
\end{table}

Equilibration raises the porosity of LSCF by $37$ to $42\%$ of its initial value, that of L5G5 by $77$ to $84\%$ and that of GDC more than twofold, a rise that includes the elastic recovery of the structures once the compaction pressure is removed, since $\phi_0$ is taken under that pressure. Between $300$ and $1100$~K the porosity of each structure varies by less than $0.6\times10^{-2}$, so the moduli at different temperatures belong to structures of nearly the same porosity.

The barostat removes the mean pressure, while shear stresses and differences between the normal stresses remain as residual stress, as measured for L5G5 in Section~S3.

\paragraph{Thermal expansion.}
\label{sec:thermal_expansion}

\begin{figure}[h]
\centering
  \includegraphics[width=0.8\columnwidth]{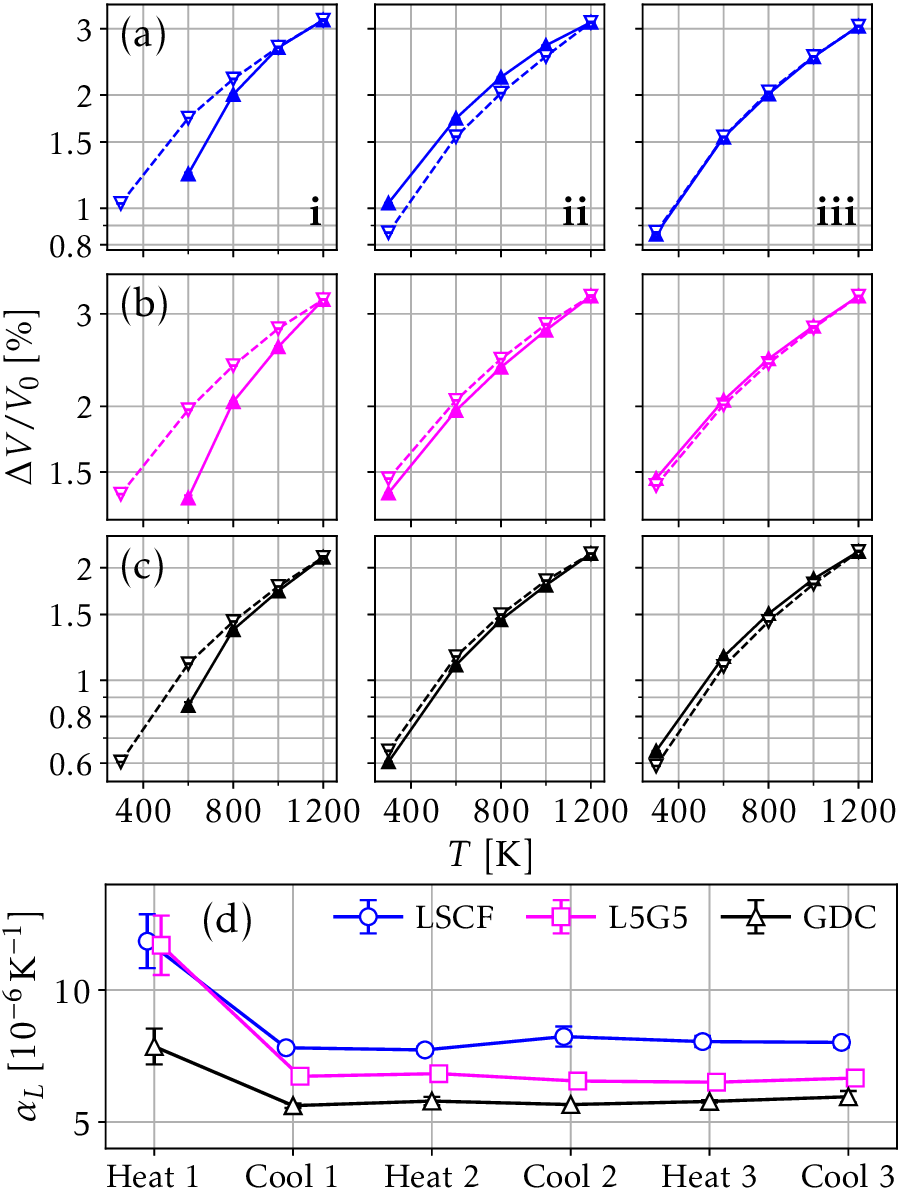}
  \caption{Three consecutive temperature cycles. (a)--(c) Volume change of LSCF, L5G5 and GDC relative to the $300$~K volume before the first heating, $V_0$, one row per structure, with the first (i), second (ii) and third (iii) cycle in separate columns. Solid lines are heating, dashed lines cooling, on a logarithmic axis that leaves out the start of the first heating, $\Delta V = 0$ at $300$~K. (d) $\alpha_L$ of each branch between $300$ and $1200$~K, with error bars from resampling and refitting (Section~S1).}
  \label{fig:tt_cycle}
\end{figure}

Figure~\ref{fig:tt_cycle} depicts the volume change and the linear thermal expansion coefficient $\alpha_L$ of the three structures through three consecutive temperature cycles.

In Fig.~\ref{fig:tt_cycle}(a--c), the first heating and the first cooling enclose a wide loop, and every structure ends the first cycle larger than it started, by $1.03\%$ for LSCF, $1.36\%$ for L5G5 and $0.60\%$ for GDC. The later cycles change the volume at least six times less. L5G5 and GDC swell slightly in the second cycle and contract in the third, whereas LSCF contracts in the second and retraces its cooling curve in the third.

In Fig.~\ref{fig:tt_cycle}(d), $\alpha_L$ of the first heating is $1.3$ to $1.8$ times that of the five later branches, which agree with one another within $0.6\times10^{-6}$~K$^{-1}$ in each structure. This suggests that the first heating adds to the thermal expansion a swelling from the partial release of the residual stress, as dilatometry shows a similar permanent elongation after the first heating in compacted Ni--Al$_2$O$_3$ preforms~\cite{Opalek2023} and in hot-pressed Cu--graphite composites, where it is attributed to the release of internal stresses~\cite{Opalek2021}. The later cycles apply no pressure that could restore that stress, which may be held mostly at the contacts between particles, since its average over the box is a shear and a difference of normal stresses whose release changes the volume little (Section~S3).

Table~\ref{tab:tt_alpha} reports $\alpha_L$ of the first heating and the first cooling, with experimental values from the literature.

\begin{table}[h]
\caption{Linear thermal expansion coefficient $\alpha_L$, in units of $10^{-6}$~K$^{-1}$, of the first heating and first cooling of Fig.~\ref{fig:tt_cycle}, referenced to the $300$~K volume of each branch, and from experiments. The first-heating values include the irreversible swelling of Fig.~\ref{fig:tt_cycle}.}
\label{tab:tt_alpha}
\centering
\small
\setlength{\tabcolsep}{3pt}
\begin{tabular}{rrccl}
\toprule
Material & Reference & $\alpha_L$ & Range [K] & Method \\
\midrule
LSCF & this work        & $13.40$ & $300$--$800$&  first heating \\
& this work        & $11.85$ & $300$--$1200$&  first heating \\
& this work        & $9.65$ & $800$--$1200$&  first heating \\
& this work & $7.81$ & $300$--$1200$ & first cooling \\
     & \cite{Kuhn2013}  & 13.19        & $773$--$1173$ & HT-XRD$^{a}$ \\
     & \cite{Sun2024}   & 14.1         & $293$--$1073$   & dilatometry \\
     & \cite{Fan2011}   & 14--15       & $773$--$973$  & dilatometry \\
     & \cite{Li2013}    & 14.6         & $293$--$973$   & dilatometry \\
     & \cite{Li2013}    & 16.9         & $293$--$1273$  & dilatometry \\
\midrule
L5G5 & this work        & $13.70$ & $300$--$800$&  first heating \\
& this work        & $11.69$ & $300$--$1200$&  first heating \\
& this work        & $9.60$ & $800$--$1200$&  first heating \\
& this work & $6.73$ & $300$--$1200$ & first cooling \\
     & \cite{Li2013}    & 13.9         & $293$--$973$   & dilatometry \\
     & \cite{Li2013}    & 15.7         & $293$--$1273$  & dilatometry \\
\midrule
GDC  & this work        & $9.13$ & $300$--$800$&  first heating \\
& this work        & $7.86$ & $300$--$1200$&  first heating \\
& this work        & $6.40$ & $800$--$1200$&  first heating \\
& this work & $5.62$ & $300$--$1200$ & first cooling \\
     & \cite{Hayashi2000} & $\approx12.6$ & $873$      & dilatometry \\
     & \cite{Li2013}    & 12.0         & $293$--$973$   & dilatometry \\
     & \cite{Li2013}    & 12.7         & $293$--$1273$  & dilatometry\\
\bottomrule
\end{tabular}
\par\smallskip{\footnotesize $^{a}$High-temperature X-ray diffraction of the lattice at $\delta = 0$.}\par

\end{table}

Within the first heating, $\alpha_L$ between $300$ and $800$~K is about $1.4$ times that between $800$ and $1200$~K in the three structures, which suggests that most of the swelling occurs below $800$~K. Over $300$--$800$~K the first heating of LSCF and L5G5 gives $13.40$ and $13.70\times10^{-6}$~K$^{-1}$, close to the $14.6$ and $13.9\times10^{-6}$~K$^{-1}$ measured by dilatometry up to $973$~K~\cite{Li2013}, although these values include the swelling.

In the later branches $\alpha_L$ decreases from LSCF to L5G5 to GDC, the same order as the dilatometry values~\cite{Li2013}, at about half their magnitude. The model holds the charges and the oxygen content fixed and so has no chemical expansion, but GDC shows the same factor of two and the first-cooling value of LSCF also lies well below the $13.19\times10^{-6}$~K$^{-1}$ of the lattice at $\delta = 0$~\cite{Kuhn2013}, which suggests that most of the difference comes from the interatomic potential.

\subsection{Bulk modulus and Poisson's ratio}

\begin{figure}[h]
    \centering
    \includegraphics[width=0.8\columnwidth]{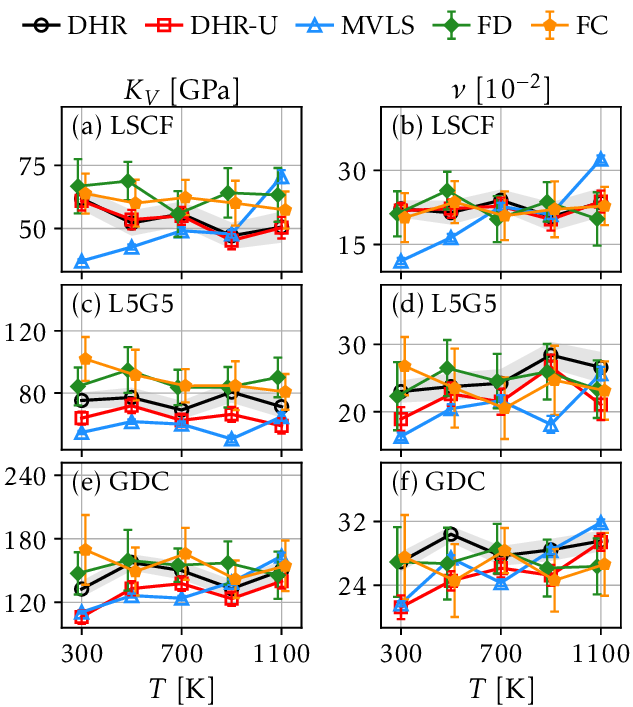}
    \caption{Voigt bulk modulus $K_V$ (left) and Poisson's ratio $\nu$ (right) of the normal block of $C$ for LSCF (a,b), L5G5 (c,d) and GDC (e,f) between $300$ and $1100$~K. Black is DHR, with the band covering its 95\% interval, red DHR-U and blue MVLS, whose uncertainties are not drawn. Green is FD, drawn $15$~K left of each temperature, and orange FC, drawn $15$~K right, with error bars covering their 95\% interval. The band and the error bars are those of one structure at each temperature.}
    \label{fig:kvnu}
\end{figure}

Figure~\ref{fig:kvnu} depicts the Voigt bulk modulus $K_V$ and the Poisson's ratio $\nu$ of the normal block of $C$ from the five estimates (Section~\ref{sec:fluct}). The two references agree with each other within twice the standard error of their difference in all $15$ cases, on $K_V$ and on $\nu$, which suggests that the fluctuation stiffness depends little on whether the layer is being stretched.

In LSCF, DHR and DHR-U agree within $1.9$~GPa on $K_V$ (Fig.~\ref{fig:kvnu}(a)). From $300$ to $1100$~K, $K_V$ of MVLS rises by $33.4$~GPa, whereas that of DHR falls from $61.8$ to $50.6$~GPa, and neither reference shows the rise, with FC between $57.3$ and $63.8$~GPa and FD between $55.7$ and $68.8$~GPa over the whole range.

In L5G5, $K_V$ of DHR-U lies $5$ to $14$~GPa below that of DHR, and MVLS lies lower still up to $900$~K (Fig.~\ref{fig:kvnu}(c)). Both references lie above the three fits at every temperature, with DHR the closest.

In GDC, DHR-U and MVLS lie between $106$ and $138$~GPa up to $700$~K, while DHR lies $9$ to $26$~GPa above DHR-U at every temperature and closer to the references (Fig.~\ref{fig:kvnu}(e)). As in LSCF, $K_V$ of MVLS rises with temperature, by $52.9$~GPa from $300$ to $1100$~K and mostly above $700$~K, whereas FC changes by $-15.1$~GPa and FD by $-1.8$~GPa.

The $\nu$ of DHR lies between $0.21$ and $0.24$ in LSCF, peaks at $0.28$ at $900$~K in L5G5 and lies between $0.27$ and $0.30$ in GDC, close to the two references (Fig.~\ref{fig:kvnu}(b,d,f)), whereas $\nu$ of MVLS is the lowest at $300$~K in LSCF and L5G5 and, in LSCF, rises by $0.21$, to $0.32$ at $1100$~K.

On $K_V$ both references lie on average $10$ to $11$~GPa above DHR, which is nonetheless the fit that falls most often within twice the standard error of its difference from them, in $11$ of the $15$ cases for FC and $8$ for FD. On $\nu$, DHR and DHR-U fall within that range of the references in $13$ to $15$ cases, and MVLS in $6$ or $7$.

\subsection{Elastic and shear moduli}

\begin{figure}[h]
    \centering
    \includegraphics[width=0.8\columnwidth]{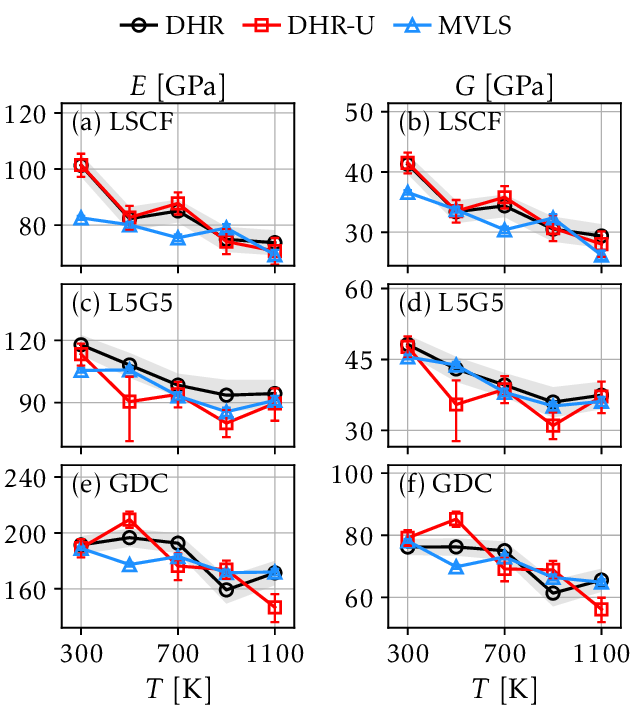}
    \caption{Voigt--Reuss--Hill elastic modulus $E$ (left) and shear modulus $G$ (right) of LSCF (a,b), L5G5 (c,d) and GDC (e,f) between $300$ and $1100$~K from the three fits. Black is DHR, with the band covering its 95\% interval as in Fig.~\ref{fig:kvnu}, red DHR-U and blue MVLS.}
    \label{fig:eg}
\end{figure}

Figure~\ref{fig:eg} depicts the Voigt--Reuss--Hill elastic modulus $E$ and shear modulus $G$ of the three fits. In the three structures, both are lower at $1100$~K than at $300$~K in every fit. In LSCF, as on $K_V$, DHR and DHR-U agree within $3.0$~GPa on $E$, and MVLS lies $18.7$~GPa below DHR at $300$~K (Fig.~\ref{fig:eg}(a)). In L5G5, DHR-U lies below DHR at every temperature, as on $K_V$, by up to $18$~GPa on $E$ at $500$~K (Fig.~\ref{fig:eg}(c,d)). In GDC, $E$ and $G$ of DHR fall between $700$ and $900$~K and rise again at $1100$~K, by $12$~GPa on $E$ (Fig.~\ref{fig:eg}(e,f)).

\subsection{Comparison with experiment}\label{sec:exp}

Table~\ref{tab:mm_300K} collects the $300$~K moduli of DHR next to published room-temperature values, with $K$ and $\nu$ the Voigt--Reuss--Hill values of Eqs.~(\ref{eq:vrh}) and (\ref{eq:engmod}), which include the shear entries of $C$ and so differ from the normal-block values of Fig.~\ref{fig:kvnu}, by up to $4.2$~GPa in $K$. The simulated layers were deformed at $300$~K without the heating that releases part of their residual stress (Fig.~\ref{fig:tt_cycle}), whereas the measured samples were sintered. Figure~S3 depicts the elastic modulus and the porosity of each structure next to those of the measured samples.

\begin{table*}[h]
\centering
\caption{Elastic, bulk and shear moduli and Poisson's ratio of the three structures at $300$~K, with the porosity $\phi$, for this work the hydrogen-probe porosity of Section~\ref{sec:porous}, and the density $\rho$. The values of this work are isothermal Voigt--Reuss--Hill moduli of DHR, from one structure deformed at $10^{6}$~s$^{-1}$, with one standard deviation of the fit, and a dash marks a quantity the reference does not report.}
\label{tab:mm_300K}
\small
\setlength{\tabcolsep}{4pt}
\begin{tabular}{llcccccl}
\toprule
Material & Reference & $\phi$ ($\rho$ [g\,cm$^{-3}$]) & $E$ [GPa] & $K$ [GPa] & $G$ [GPa] & $\nu$ & Method \\
\midrule
LSCF & this work           & 0.146 (5.11)  & $101.3\pm2.0$  &$61.8\pm2.2$  & $41.3\pm0.8$ & $0.227\pm0.008$ & DHR\\
     & \cite{Kim2017}      & -- (6.15)  & 158           & --            & --            & 0.310              & ultrasonic \\
     & \cite{Chen2013nano} & 0.052 (5.96)  & $174.3\pm2.8$ & --            & --            & --              & nanoindentation \\
     & \cite{Chen2013nano} & 0.287 (4.50)  & $80.2\pm1.9$  & --            & --            & --              & nanoindentation \\
     & \cite{Chen2013nano} & 0.449 (3.48)  & $34.2\pm2.1$  & --            & --            & --              & nanoindentation \\
     & \cite{Chen2014thesis} & 0.152  & 117.2 & --            & --            & 0.27              & finite elements, film \\
     & \cite{Chen2014thesis} & 0.469  & 28.4  & --            & --            & 0.19              & finite elements, film \\
     & \cite{Araki2013}    & dense  & 85--120       & --            & --            & --              & compression \\
\midrule
L5G5 & this work           & 0.129 (5.46)  & $117.9\pm2.4$ & $71.0\pm2.6$  & $48.2\pm1.0$ & $0.223\pm0.008$& DHR \\
     & \cite{Kim2017} & -- (6.71)  & 189  & --            & --            & 0.312              & ultrasonic \\
     & \cite{Li2013}       & 0.055  & 119           & --            & --            & --              & nanoindentation \\
\midrule
GDC  & this work           & 0.034 (6.50)  & $191.4\pm3.2$ & $130.6\pm4.0$ & $76.2\pm1.3$& $0.256\pm0.006$ & DHR \\
     & \cite{Kim2017}      & -- (7.17) & 215           & --            & --            & 0.310              & ultrasonic \\
     & \cite{Selcuk1997}   & 0.05   & 197           & --            & --            & --              & impulse excitation \\
     & \cite{Gao2017}      & 0.03   & 204           & --            & --            & --              & resonant ultrasound \\
     & \cite{Morales2010}  & 0.03   & 202           & --            & --            & --              & nanoindentation \\
     & \cite{Amezawa2011}  & 0.04   & 180           & --            & --            & --              & resonance \\
     & \cite{Fan2013}      & 0.10   & 144           & --            & --            & --              & resonant ultrasound \\
     & \cite{Hashida2009}  & --     & 160           & --            & --            & --              & small punch \\
\bottomrule
\end{tabular}

\end{table*}

For LSCF, $E = 101.3$~GPa at $\phi = 0.146$ lies between the $174.3$ and $80.2$~GPa measured by nanoindentation at $\phi = 0.052$ and $0.287$~\cite{Chen2013nano}, below a straight line through them on both the porosity and the density scales.

In finite-element calculations porosity also lowers Poisson's ratio, from the $0.30$ assumed for the solid to $0.27$ at $\phi = 0.152$ and $0.19$ at $\phi = 0.469$~\cite{Chen2014thesis}. Our Voigt--Reuss--Hill value of $0.227$ lies below the $0.310$ measured by ultrasound on dense LSCF~\cite{Kim2017} and below the finite-element value at similar porosity.

For GDC, $E = 191.4$~GPa at $\phi = 0.034$ lies within the $180$ to $215$~GPa reported for dense and nearly dense GDC~\cite{Kim2017,Selcuk1997,Amezawa2011,Gao2017,Morales2010}. Our structure is lighter than the specimen of Ref.~\cite{Kim2017}, and both its modulus and its Poisson's ratio lie below those of that specimen.

For L5G5, $E = 117.9$~GPa at $\phi = 0.129$ lies below the $189$~GPa measured by ultrasound on the denser LSCF50\%--GDC50\% composite of Ref.~\cite{Kim2017}, and is close to the $119$~GPa measured by nanoindentation at a lower porosity on a sintered $50$~wt\% composite of La$_{0.58}$Sr$_{0.4}$Co$_{0.2}$Fe$_{0.8}$O$_{3-\delta}$ and Ce$_{0.8}$Gd$_{0.2}$O$_{2}$, the same mass ratio as L5G5~\cite{Li2013}. As in Ref.~\cite{Kim2017}, L5G5 lies between its parents in modulus and density. Its Poisson's ratio is close to that of LSCF, whereas Ref.~\cite{Kim2017} finds nearly the same $0.31$ for every composition.

\section{Discussion and conclusions}

The compacted structures remain out of equilibrium, with a residual stress that keeps relaxing (Sections~S3 and~S5). The results suggest that this relaxation contributes to the irreversible swelling of the first heating and gives rise to the stress drift while the layers are deformed. A first heating of each layer free of mechanical constraint, before the stack is assembled, could then let this swelling occur outside the stack and so reduce early cracking.

The model proposed here is designed to separate the relaxation from the elastic response within the deformation runs, and if its drift and strain-history terms take up the relaxation, the moduli may be obtained before it ends, with the $21$ elastic constants of a porous layer at operating temperature taken from the same six runs as a conventional calculation. The whitening moves $K_V$ of L5G5 and GDC towards the references and leaves that of LSCF nearly unchanged, which may reflect that the residuals of LSCF are the least correlated of the three (Section~S4).

Within each run the drift grows in proportion to the strain, so a fit without drift or strain-history terms, such as MVLS, can count it as stiffness. The moduli are then lowered when the stress relaxes against the deformation and raised when it drifts along with it. This may explain why MVLS gives lower bulk moduli and Poisson's ratios than DHR at $300$~K in the three structures, and why its bulk modulus rises with temperature in GDC and in LSCF, whereas neither fluctuation reference shows such a rise. Over the $15$ cases MVLS lies on the side of DHR that the sign of the fitted drift rate of the mean normal stress predicts in $12$ (Section~S5).

On $K_V$ the two references agree with each other while lying above DHR, so the gap may not come from the applied strain. One possible reason is that the fluctuations follow the box motion faster than about a nanosecond, the length of the blocks from which the settling is removed, while the fits also use the stress over the $10$~ns of the deformation window, which would make the stiffness of these layers depend on the time over which it is measured, as found for the shear modulus of simulated glasses~\cite{Wittmer2013}. A bias common to both references may also contribute, since they share the structure, the thermostat and the barostat, and the strain fluctuations of NPT molecular dynamics depend on the barostat parameter~\cite{Clavier2017}. Following the stress after a fixed strain could measure this time dependence directly, and repeating the deformation at several strain rates could separate the strain-history term from a nonlinear elastic response~\cite{Brugger1964}.

At $300$~K the elastic modulus of DHR lies within or just below the range measured for each material, and its Poisson's ratio below the measured values (Table~\ref{tab:mm_300K}). Simulated layers may help fill the gap between dense ceramics measured at high temperature and porous ones measured at room temperature~\cite{Chen2013nano,Fan2013}, since they can be compacted to the porosities of sintered samples and deformed at the operating temperature.

The same protocol could be applied to the other layers of a cell, from the porous anode to the dense electrolyte, given an interatomic potential validated for their elements, and the resulting elastic matrices could enter the stack models that predict the stress in each layer during thermal cycling~\cite{Nakajo2012partII}. Varying the compaction pressure could give the moduli at other porosities, for comparison with the porosity dependence measured by nanoindentation~\cite{Chen2013nano}, and compacting the particles of two layers against each other could give the residual stress and the stiffness at their interface, where delamination occurs~\cite{Minh1993,ZarabiGolkhatmi2022}.

In summary, porous LSCF, GDC and L5G5 layers were built by compacting nanoparticles in molecular dynamics, and they retain a residual stress that keeps relaxing after the compaction. The first heating swells the three structures irreversibly, while in the later cycles their linear expansion coefficient follows the order measured by dilatometry at about half its magnitude. During deformation their stress keeps drifting, and the bulk modulus of a conventional least-squares fit rises with temperature in LSCF and GDC whereas the fluctuations of the simulation box show no such rise, which suggests that a fit without drift counts part of the relaxation as stiffness. The drift--history regression developed here fits the drift and the strain-history term together with the elastic matrix, and so gives, from six deformation runs, the $21$ elastic constants of the porous layers between $300$ and $1100$~K, a range in which data for porous LSCF and GDC remain scarce. At $300$~K its elastic modulus lies within or just below the range measured on sintered samples, and in the three structures the elastic and shear moduli are lower at $1100$~K than at $300$~K.

\section*{Data availability}

The parent structures are available from the NOMAD database~\cite{Scheidgen2023}, entry \texttt{aktyBjEcAtM1411FSF1wxjMFS6mb} for the rhombohedral Sr$_2$La$_3$Fe$_4$CoO$_{15}$ cell used for LSCF and entry \texttt{QuLo3qMptpiqa127WNChquWyHQDj} for the triclinic Ce$_9$GdO$_{20}$ cell used for GDC.
\section*{Code availability}

The Python code that fits the stress model of Eq.~(\ref{eq:model}) by DHR and DHR-U, and the elastic constants by MVLS, is available on figshare at \url{https://doi.org/10.6084/m9.figshare.34955965} under the MIT license. The same deposit holds the stress and box records of the six deformation runs of each of the $15$ cases, from which the code reproduces the values of the three fits in Table~\ref{tab:mm_300K} and Figs.~\ref{fig:kvnu} and~\ref{fig:eg}. The complete code of this work is available on figshare at \url{10.6084/m9.figshare.34955965}.

\section*{Declaration of competing interest}

The authors declare no competing interests.

\section*{CRediT authorship contribution statement}

\textbf{Felipe Hawthorne:} Conceptualization, Data curation, Formal analysis, Investigation, Methodology, Software, Validation, Visualization, Writing -- original draft, Writing -- review \& editing. \textbf{Pedro A. Santos-Florez:} Methodology. \textbf{Levy A. Galindo:} Methodology. \textbf{Thiago Lopes:} Writing -- review \& editing. \textbf{Nigel P. Brandon:} Supervision, Writing -- review \& editing. \textbf{Erich A. M\"{u}ller:} Supervision, Writing -- review \& editing. \textbf{Cristiano F. Woellner:} Conceptualization, Funding acquisition, Project administration, Resources, Supervision, Writing -- review \& editing. \textbf{Daniela A. Damasceno:} Conceptualization, Funding acquisition, Project administration, Resources, Supervision, Writing -- review \& editing.

\section*{Declaration of generative AI and AI-assisted technologies in the manuscript preparation process}

During the preparation of this work the authors used Claude (Anthropic) to debug code and to review the text. After using this tool, the authors reviewed and edited the content as needed and take full responsibility for the content of the published article.

\section*{Acknowledgements}

D.A.D. acknowledges support from an Eric and Wendy Schmidt AI in Science Global Faculty Fellowship. F.H. and C.F.W. acknowledge financial support from CNPq and CAPES. The authors acknowledge the computing resources of the Center for Computing in Engineering and Sciences at Unicamp, made available under FAPESP grant 2013/08293-7; the HPC cluster Coaraci, made available under FAPESP grant 2019/17874-0; and the SDumont cluster of the Laboratório Nacional de Computação Científica (LNCC), made available under the SINAPAD/2014 project 01.14.192.00. E.A.M. is grateful to the UK Materials and Molecular Modelling Hub for computational resources, which is partially funded by EPSRC(EP/T022213/1, EP/W032260/1, and EP/P020194/1) and FAPESP for support through the São Paulo Excellence Chair Grant 2020/01177-5.

\bibliographystyle{elsarticle-num}
\bibliography{refs}

\end{document}


\maketitle

The structures and fits are named as in the main text. LSCF is the La$_{0.6}$Sr$_{0.4}$Co$_{0.2}$Fe$_{0.8}$O$_{3-\delta}$ cathode, GDC the gadolinium-doped ceria and L5G5 their composite of equal numbers of nanoparticles. DHR is the drift--history regression of Section~\ref{sec:derivation}, DHR-U the same fit before the whitening and MVLS the conventional multivariate least-squares fit of the stress against the strain.

\section{\texorpdfstring{Interaction model, charges, structure composition and simulation settings}{Interaction model, charges, structure composition and simulation settings}}\label{secA1}

Table~\ref{tab:ff} lists the Born--Mayer--Huggins parameters of
Eq.~(1) of the main text as used in every simulation of this work, taken from the
parametrization of Ref.~\cite{Li2021}, applied there to a composite of La$_{0.8}$Sr$_{0.2}$Co$_{0.2}$Fe$_{0.8}$O$_{3-\delta}$ and Gd$_{0.2}$Ce$_{0.8}$O$_{1.9}$. Short-range terms exist only for the
cation--oxygen and oxygen--oxygen pairs, every other pair interacting through
the Coulomb term alone. The dispersion coefficient $D_{ij}$ is nonzero only for
the oxygen--oxygen and gadolinium--oxygen pairs. The gadolinium row is the
Gd$^{4+}$--O$^{2-}$ entry of Ref.~\cite{Li2021}, and the $+4$ used here follows
that label, whereas Gd is trivalent in doped ceria.

\begin{table}[h]
\centering
\caption{Born--Mayer--Huggins parameters used throughout, in the form of
Eq.~(1) of the main text.}
\label{tab:ff}
\setlength{\tabcolsep}{5pt}
\begin{tabular}{lccc}
\toprule
pair & $A_{ij}$ [eV] & $\ell_{ij}$ [\text{\AA}] & $D_{ij}$ [eV\text{\AA}$^{6}$] \\
\midrule
O--O   & 22764.30 & 0.149 & 43.83 \\
Sr--O  &   959.10 & 0.372 & 0     \\
La--O  &  1545.21 & 0.359 & 0     \\
Fe--O  &  1207.60 & 0.308 & 0     \\
Co--O  &  1329.82 & 0.309 & 0     \\
Ce--O  &  1986.83 & 0.351 & 0     \\
Gd--O  &  2222.96 & 0.345 & 0.34  \\
\bottomrule
\end{tabular}
\end{table}

The structures were carved from periodic supercells along surfaces that terminate on oxygen, which leaves each particle richer in oxygen than the bulk formula it was cut from.

Counted atom by atom from the production configurations, the LSCF particle is La$_{0.603}$Sr$_{0.402}$Co$_{0.203}$Fe$_{0.797}$O$_{3.006}$, an oxygen-stoichiometric cathode composition to within $\delta = -0.006$, and the ceria particle is Gd$_{0.0966}$Ce$_{0.9034}$O$_{2.050}$, whose dopant level is that of GDC but whose oxygen content exceeds the stoichiometric O$_{1.95}$ by $5.1\%$ and the O$_{2}$ of undoped ceria by $2.5\%$, with no oxygen vacancies. L5G5 carries both sublattices in the proportions of the pure structures.

The charges of Eq.~(1) of the main text are effective parameters of the rigid-ion model, distinct from formal valences. In these oxides the transition-metal and cerium sublattices are mixed-valent, and the oxygen content departs from the stoichiometric formula, so a single charge per species stands for an average over sites. In each parent composition, one species carries the charge that makes the cell electrically neutral at the composition counted above, while the others keep integer values. In LSCF the charges are $+2$ for Sr, $+3$ for La, Fe and Co and $-1.868$ for O, and in GDC they are $+4$ for Gd, $-2$ for O and $+4.111$ for Ce. L5G5 carries both sublattices with the charges of its parents, so its two oxygen sublattices keep different charges. Neutrality was imposed since the periodic Coulomb sum of a cell with a net charge converges only with an added uniform background charge.

The structures were compacted with a timestep of $0.1$~fs and Nos\'{e}--Hoover damping times of $0.01$ and $0.1$~ps for the thermostat and the barostat. After a zero-pressure equilibration of $5$~ps for GDC and $20$~ps for L5G5, the ramps went through $0 \to 1$, $1 \to 10$, $10 \to 50$, $50 \to 100$, $100 \to 5\times10^{3}$ and $5\times10^{3} \to 5\times10^{4}$~bar, over $20$~ps each for L5G5 and over $20$ to $50$~ps for GDC. L5G5 and LSCF were then taken to $15$~GPa, and GDC was stopped at $25$~GPa inside a ramp towards $50$~GPa. The deformation runs used a timestep of $5$~fs and damping times of $0.5$ and $5$~ps, and the strains measured from the first recorded state were shifted by the median of their first ten values, since the barostatted axes jump between the first two records. The Coulomb accuracy was $10^{-3}$ in the GDC compaction.

The slow settling of the box adds to its thermal motion in the fluctuation runs. It was removed by splitting the strain record of each run into blocks of $1$~ns, fitting a straight line to each block and taking the covariance of the residuals, pooled over the blocks with two degrees of freedom removed per block for the line. The uncertainty is the standard deviation over resamplings of the blocks.

The error of $\alpha_L$ drawn in Fig.~3(d) of the main text combines in quadrature the spread of the slopes refitted on the resampled volumes with half the range of three refits that leave out the $300$~K point, leave out the $1200$~K point or use only the second half of each sampling window.

\section{Derivation of the stress model and of its fit}\label{sec:derivation}

\subsection{Stress model}

The model of the main text follows from the superposition principle of linear viscoelasticity~\cite{Markovitz1977}, in which every increment of strain adds to the stress a contribution that depends on the time elapsed since it was applied. The stress that the structure would have without strain is added to this, on the assumption that the settling of the unstrained structure does not depend on the strain, since the part of the settling set off by the strain is carried by the history term,
\begin{equation}
  \vec{\sigma}(t)=\vec{\sigma}_0(t)+\int_0^{t}R(t-s)\,\dot{\vec{\varepsilon}}(s)\,\mathrm{d}s,
  \label{eq:si_boltzmann}
\end{equation}
where $t$ is the time since the start of the run, $\vec{\sigma}(t)$ is the stress, $\vec{\sigma}_0(t)$ is the stress that the structure would have at that time without strain, $\dot{\vec{\varepsilon}}(s)$ is the strain rate at the earlier time $s$, and $R(\tau)$ is the $6\times6$ matrix that gives the stress a time $\tau$ after a unit step of strain. The strain is zero at the start of the run, so an integration by parts gives
\begin{equation}
  \int_0^{t}R(t-s)\,\dot{\vec{\varepsilon}}(s)\,\mathrm{d}s
  =R(0)\,\vec{\varepsilon}(t)+\int_0^{t}R'(t-s)\,\vec{\varepsilon}(s)\,\mathrm{d}s,
  \label{eq:si_parts}
\end{equation}
where $\vec{\varepsilon}(t)$ is the strain and $R'(\tau)$ is the derivative of $R(\tau)$. The term in $R(0)$ is the response to the current strain, and the integral that remains depends on the whole strain history.

Over the fitted window $R(\tau)$ is taken as a straight line, $R(\tau)=C+M\tau$, so $R(0)=C$ and $R'=M$. On a ramp at one rate the time since the strain was applied grows in proportion to the strain, so $M$ also takes up the curvature of the response (Section~S5), and $C$ is the slope at zero strain of the stress fitted over the window, which need not equal the stiffness of the structure at $\tau=0$. 

The stress of the unstrained structure is written as $\vec{\sigma}_0(t)=\vec{b}+\vec{D}(t)$, where $\vec{b}$ is its value at the start of the run, the residual stress, and $\vec{D}(t)$ is its change since then, the drift, which is zero at the start. With the thermal fluctuation $\vec{\eta}$ added, the stress at state $k$ of run $f$ is
\begin{equation}
  \vec{\sigma}_{f,k}=C\vec{\varepsilon}_{f,k}+\vec{b}_f+M\vec{I}_{f,k}+\vec{D}_k+\vec{\eta}_{f,k},
  \qquad
  \vec{I}_{f,k}=\int_0^{t_k}\vec{\varepsilon}_f(s)\,\mathrm{d}s,
  \label{eq:si_model}
\end{equation}
where $t_k$ is the time of state $k$ and $\vec{I}_{f,k}$ is the accumulated strain, which is the model equation of DHR in the main text. The six runs start from the same structure, and $\vec{D}_k$ is assumed to be the same in all of them, whereas $\vec{b}_f$ is fitted for each run, since the barostat of a tensile run holds two of its normal stresses at zero and the shear runs keep the box of the equilibrated structure.

The drift is taken as a straight line in time,
\begin{equation}
  \vec{D}_k=\vec{d}\,t_k,
  \label{eq:si_drift}
\end{equation}
where $t_k$ is the time of state $k$ and $\vec{d}$ holds the six drift rates. Fitted over the window, $\vec{d}$ is the average rate of relaxation, and a drift that slows within the window enters the fit through this average.

The matrix $M$ is given the form that the elastic matrix of an isotropic solid has, with the rate $m_K$ in the place of the bulk modulus and the rate $m_G$ in the place of the shear modulus,
\begin{equation}
  [M\vec{I}]_i=
  \begin{cases}
    m_K I_{\mathrm{v}}+2m_G\left(I_i-\tfrac{1}{3}I_{\mathrm{v}}\right), & i\in\{xx,yy,zz\},\\
    m_G I_i, & \text{otherwise},
  \end{cases}
  \label{eq:si_mi}
\end{equation}
where $i$ is the stress component, $xx$, $yy$ and $zz$ being the normal ones, and $I_{\mathrm{v}}=I_{xx}+I_{yy}+I_{zz}$. On a ramp at a constant rate $\dot\varepsilon$ the strain is $\varepsilon=\dot\varepsilon t$ and the accumulated strain is $I=\dot\varepsilon t^2/2=\varepsilon^2/(2\dot\varepsilon)$, so $M\vec{I}$ has the form of a stress quadratic in the strain~\cite{Brugger1964}.

\subsection{Bayesian regression}

For the component $i$ of the stress, Eq.~(\ref{eq:si_model}) reads
\begin{equation}
  \sigma_{f,k,i}=\sum_{l=1}^{6}C_{il}\,\varepsilon_{f,k,l}+[M\vec{I}_{f,k}]_i+b_{f,i}+d_i\,t_k+\eta_{f,k,i},
  \label{eq:si_row}
\end{equation}
where $l$ runs over the six strain components, and every term but the last is an unknown multiplied by a quantity known from the run. There is one such equation for each stress component, state and run, $N$ in total. With the $P=65$ unknowns collected in $\vec{\theta}$, they are written as $\vec{\sigma}=Z\vec{\theta}+\vec{\eta}$, as in the main text, where $\vec{\sigma}$ holds the left-hand sides, each row of $Z$ holds the known quantities of one equation and $\vec{\eta}$ holds the fluctuations. Each column of $Z$ is divided by its root mean square and the corresponding unknown is multiplied by it, so every scaled unknown has the units of stress and one prior serves all of them.

Bayes' theorem~\cite{Bishop2006} gives the probability of the unknowns given the data,
\begin{equation}
  p(\vec{\theta}\,|\,\vec{\sigma})=\frac{p(\vec{\sigma}\,|\,\vec{\theta})\,p(\vec{\theta})}{p(\vec{\sigma})},
  \label{eq:si_bayes}
\end{equation}
where the prior $p(\vec{\theta})$ is the probability given to the unknowns before the data, the likelihood $p(\vec{\sigma}\,|\,\vec{\theta})$ is the probability of the data for given unknowns, the evidence $p(\vec{\sigma})$ is the probability of the data with the unknowns integrated out, and $p(\vec{\theta}\,|\,\vec{\sigma})$ is the posterior. For independent fluctuations of zero mean and variance $\beta^{-1}$ and a prior of zero mean and variance $\lambda^{-1}$, both normal,
\begin{equation}
  p(\vec{\sigma}\,|\,\vec{\theta})=\left(\frac{\beta}{2\pi}\right)^{N/2}\exp\!\left(-\frac{\beta}{2}\,|\vec{\sigma}-Z\vec{\theta}|^2\right),
  \qquad
  p(\vec{\theta})=\left(\frac{\lambda}{2\pi}\right)^{P/2}\exp\!\left(-\frac{\lambda}{2}\,|\vec{\theta}|^2\right).
  \label{eq:si_like}
\end{equation}
The exponent of their product is quadratic in $\vec{\theta}$, and completing the square gives
\begin{equation}
  \beta\,|\vec{\sigma}-Z\vec{\theta}|^2+\lambda\,|\vec{\theta}|^2
  =(\vec{\theta}-\vec{m})^{\rm T}S^{-1}(\vec{\theta}-\vec{m})+\beta\,|\vec{\sigma}-Z\vec{m}|^2+\lambda\,|\vec{m}|^2,
  \label{eq:si_square}
\end{equation}
with
\begin{equation}
  S=\left(\beta Z^{\rm T}Z+\lambda\mathds{1}\right)^{-1},\qquad \vec{m}=\beta SZ^{\rm T}\vec{\sigma},
  \label{eq:si_posterior}
\end{equation}
where $\mathds{1}$ is the identity. Only the first term on the right of Eq.~(\ref{eq:si_square}) depends on $\vec{\theta}$, so the posterior is a normal distribution of mean $\vec{m}$ and covariance $S$, as quoted in the main text. The mean is also the $\vec{\theta}$ that minimizes the left-hand side of Eq.~(\ref{eq:si_square}), the sum of the squared errors with a penalty $\lambda/\beta$ on the size of the unknowns, known as ridge regression~\cite{HoerlKennard1970}. The penalty acts on the combinations of unknowns that the data determine weakly.

The evidence is the integral of the product of the two distributions of Eq.~(\ref{eq:si_like}) over $\vec{\theta}$, which with Eq.~(\ref{eq:si_square}) is
\begin{equation}
  \ln p(\vec{\sigma})=\frac{N}{2}\ln\beta+\frac{P}{2}\ln\lambda-\frac{\beta}{2}\,|\vec{\sigma}-Z\vec{m}|^2-\frac{\lambda}{2}\,|\vec{m}|^2
  +\frac{1}{2}\ln\det S-\frac{N}{2}\ln 2\pi.
  \label{eq:si_evidence}
\end{equation}
Setting its derivatives with respect to $\lambda$ and $\beta$ to zero gives~\cite{MacKay1992,Bishop2006}
\begin{equation}
  \lambda=\frac{\gamma}{|\vec{m}|^2},\qquad
  \beta=\frac{N-\gamma}{|\vec{\sigma}-Z\vec{m}|^2},\qquad
  \gamma=\sum_{p=1}^{P}\frac{\beta s_p}{\lambda+\beta s_p},
  \label{eq:si_mackay}
\end{equation}
where $s_p$ are the eigenvalues of $Z^{\rm T}Z$ and $\gamma$, which lies between $0$ and $P$, counts the unknowns that the data determine. Equations~(\ref{eq:si_posterior}) and (\ref{eq:si_mackay}) depend on each other and are evaluated alternately until $\beta$ and $\lambda$ stop changing.

\subsection{Whitening}

Equation~(\ref{eq:si_like}) assumes independent fluctuations, whereas those of the recorded stresses are correlated. They are described by the first-order autoregressive process of the main text~\cite{CochraneOrcutt1949},
\begin{equation}
  \eta_{f,k,i}=\rho_{f,i}\,\eta_{f,k-1,i}+u_{f,k,i},
  \label{eq:si_ar1}
\end{equation}
where $\rho_{f,i}$ is a constant for each run and component and $u_{f,k,i}$ is independent from one state to the next. Subtracting $\rho_{f,i}$ times Eq.~(\ref{eq:si_row}) at state $k-1$ from the same equation at state $k$ gives
\begin{equation}
\begin{split}
  \sigma_{f,k,i}-\rho_{f,i}\,\sigma_{f,k-1,i}=&\ \sum_{l=1}^{6}C_{il}\left(\varepsilon_{f,k,l}-\rho_{f,i}\,\varepsilon_{f,k-1,l}\right)
  +\left[M\!\left(\vec{I}_{f,k}-\rho_{f,i}\,\vec{I}_{f,k-1}\right)\right]_i\\
  &+(1-\rho_{f,i})\,b_{f,i}
  +d_i\left(t_k-\rho_{f,i}\,t_{k-1}\right)+u_{f,k,i},
\end{split}
\label{eq:si_diff}
\end{equation}
which has the same unknowns and, if the residuals follow Eq.~(\ref{eq:si_ar1}), an error that is independent in time.

The six $u_{f,k,i}$ of a state still have a covariance $\Sigma_f$ between them, so the six equations of a state, taken as a vector, are multiplied by $\Sigma_f^{-1/2}$, after which the covariance of the error is $\Sigma_f^{-1/2}\,\Sigma_f\,\Sigma_f^{-1/2}=\mathds{1}$. The transformed equations then have errors close to independent and of equal variance, as Eq.~(\ref{eq:si_like}) assumes, and the regression above is applied to them, with $\vec{\sigma}$ and $Z$ built from their left-hand sides and known quantities. This is the transformation of generalized least squares~\cite{Aitken1936}. The values of $\rho_{f,i}$ and $\Sigma_f$ are obtained from the residuals as described in the main text.


\section{Residual stress of L5G5 after each temperature cycle}\label{sec:nvt_cycles}

\begin{figure}[h]
\centering
  \includegraphics[width=0.6\textwidth]{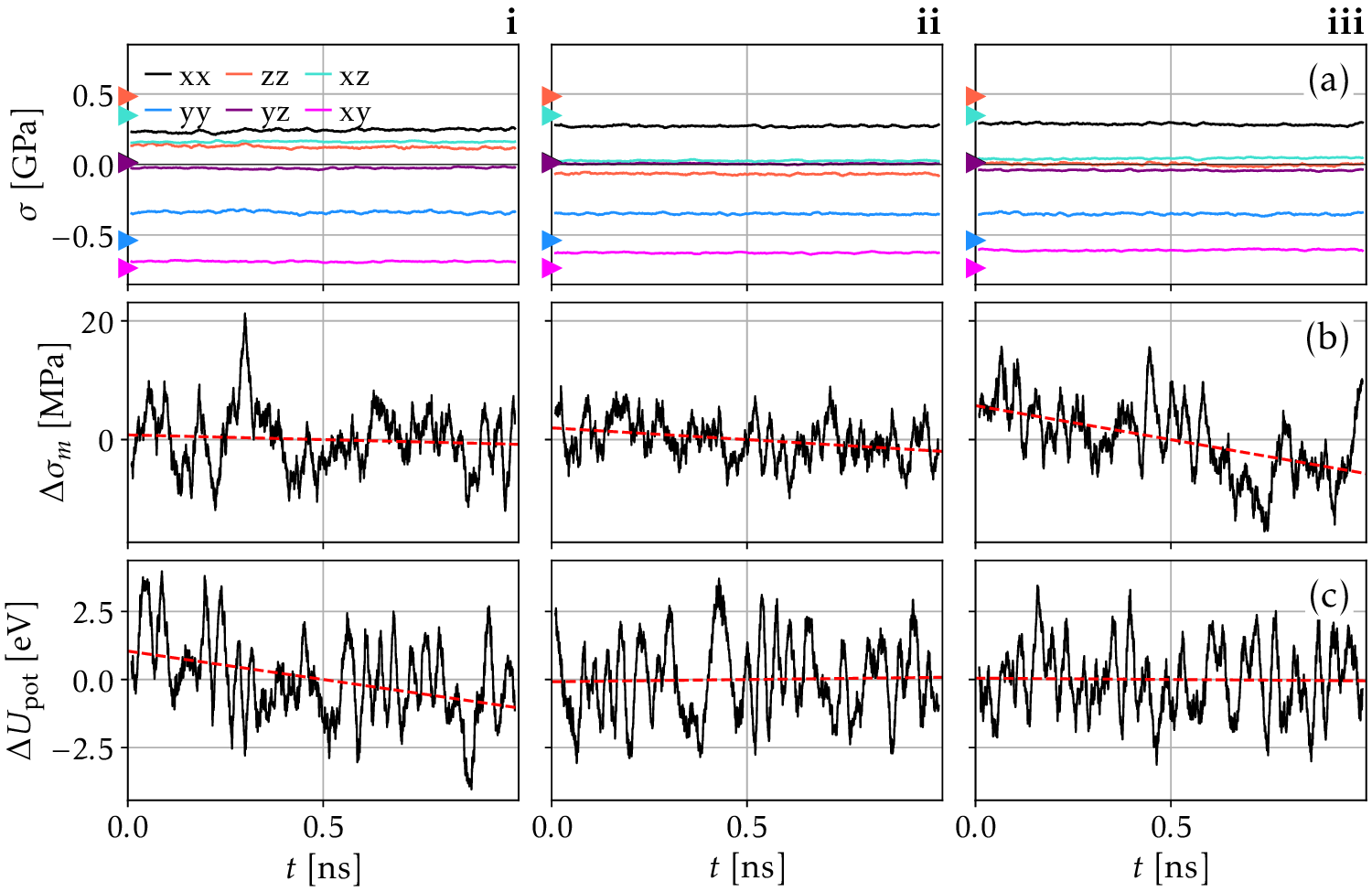}
  \caption{L5G5 at fixed box and $300$~K after the first (i), second (ii) and third (iii) temperature cycle. (a) The six stress components, as a running mean over $20$~ps, with the stresses before the cycles as triangles on the left axis. (b) Mean normal stress and (c) potential energy, relative to their means over the run, with a fitted straight line (dashed).}
  \label{fig:nvt_cycles}
\end{figure}

The residual stress of L5G5 was measured at fixed box and $300$~K, in runs of $1$~ns started from the final state of each of the three temperature cycles of the main text, with a timestep of $5$~fs, a Nos\'e--Hoover thermostat of damping time $0.5$~ps and the six stresses recorded every $0.5$~ps. The stresses before the cycles are those at the start of the three shear runs at $300$~K, which also keep the box fixed, taken after the $2.5$~ns equilibration of the deformation protocol on a trajectory separate from the cycles that starts from the same compacted structure. Table~\ref{tab:nvt_stress} lists the time average of each stress component, and Fig.~\ref{fig:nvt_cycles} shows the runs.

\begin{table}[h]
\centering
\caption{Residual stress of L5G5 at fixed box and $300$~K before the temperature cycles and after each of them, in GPa.}
\label{tab:nvt_stress}
\small
\begin{tabular}{lrrrrrr}
\toprule
 & $\sigma_{xx}$ & $\sigma_{yy}$ & $\sigma_{zz}$ & $\sigma_{yz}$ & $\sigma_{xz}$ & $\sigma_{xy}$ \\
\midrule
before the cycles & $+0.02$ & $-0.54$ & $+0.48$ & $+0.01$ & $+0.35$ & $-0.73$ \\
after cycle i & $+0.24$ & $-0.34$ & $+0.12$ & $-0.03$ & $+0.16$ & $-0.69$ \\
after cycle ii & $+0.27$ & $-0.35$ & $-0.07$ & $+0.01$ & $+0.03$ & $-0.63$ \\
after cycle iii & $+0.29$ & $-0.35$ & $0.00$ & $-0.04$ & $+0.04$ & $-0.61$ \\
\bottomrule
\end{tabular}
\end{table}

The mean normal stress stays within $0.05$~GPa of zero in the four states, as the barostat of the cycles imposes, so the residual stress consists of shear and of differences between the normal stresses.

The cycles change this stress, the first more than the following two. By the end of the third cycle $\sigma_{zz}$ and $\sigma_{xz}$ have fallen from $0.48$ and $0.35$~GPa to within $0.05$~GPa of zero, whereas $\sigma_{xy}$, the largest component, keeps more than four fifths of its value and $\sigma_{xx}$ rises from $0.02$ to $0.29$~GPa.

The mean normal stress after the third cycle and the potential energy after the first still change slowly at fixed box (Fig.~\ref{fig:nvt_cycles}(b,c)), which suggests that the structure keeps relaxing after the cycles, consistent with the drift of Eq.~(7) of the main text.

\section{Correlation of the residuals before and after the whitening}\label{secAcorr}

\begin{figure}[h]
\centering
  \includegraphics[width=0.6\textwidth]{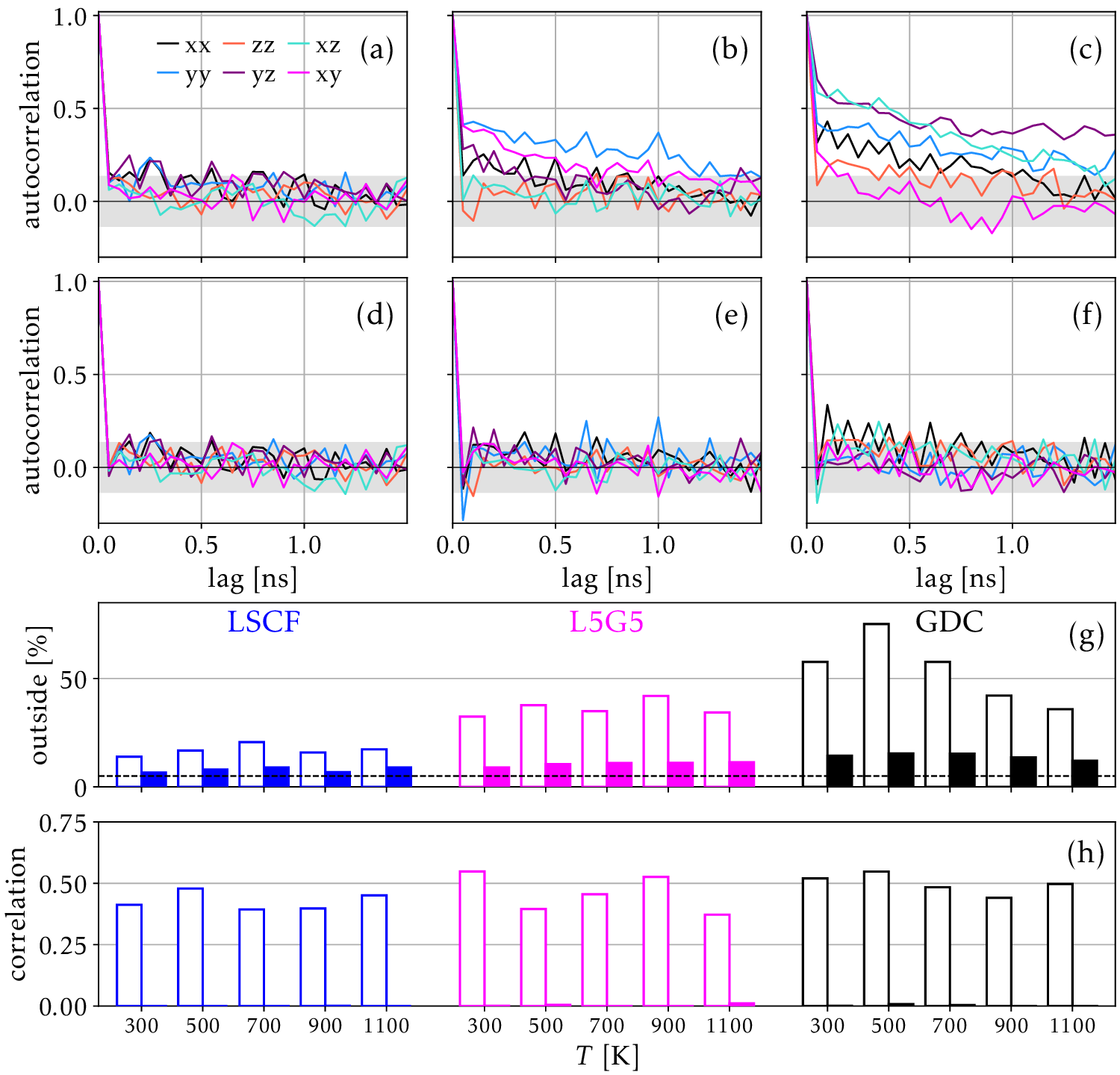}
  \caption{Correlation of the residuals before and after the whitening. (a)--(c) Autocorrelation of the six stress components of the residual of DHR-U against the lag, for the tensile run along $x$ of LSCF, L5G5 and GDC at $300$~K. (d)--(f) The same for the errors of the transformed equations of DHR. The grey band holds $95\%$ of the values for $205$ independent states. (g) Share of the autocorrelations outside the band, over the six runs, six components and thirty lags of each case, before (open bars) and after (filled bars) the whitening, with the $5\%$ of independent values as the dashed line. (h) Largest correlation between two stress components over the six runs of each case, before (open bars) and after (filled bars).}
  \label{fig:noise_corr}
\end{figure}

Figure~\ref{fig:noise_corr} depicts the correlation of the residuals before and after the whitening. The autocorrelation at a given lag is the correlation between the residual of a stress component at one state and at the state that lag later. 

In the tensile runs along $x$ at $300$~K, the residuals of L5G5 and GDC stay correlated over many states before the whitening (Fig.~\ref{fig:noise_corr}(b,c)), and over all runs $32$ to $75\%$ of their autocorrelations fall outside the band, against $14$ to $21\%$ in LSCF, while the largest correlation between two stress components of a state is $0.37$ to $0.55$. After the whitening that largest correlation falls below $0.02$ and the share outside the band to $7$ to $15\%$, highest in GDC and still above the $5\%$ of independent values, so the errors of the transformed equations are close to independent.

\section{Fitted drift and strain-history rates}\label{sec:drift_rates}

Table~\ref{tab:drift_rates} lists the drift rate of the mean normal stress of DHR, $\bar{d}=(d_{xx}+d_{yy}+d_{zz})/3$, from the rates $\vec{d}$ of Eq.~(7) of the main text, with its posterior standard deviation. A negative rate moves the normal stresses towards compression as the run proceeds and subtracts from the stress of a deformation run a part that grows with the strain. A fit without drift can then return a lower stiffness, and a positive rate the opposite.

\begin{table}[h]
\centering
\caption{Drift rate of the mean normal stress of DHR, $\bar{d}$, in MPa\,ns$^{-1}$, with its posterior standard deviation. Stress is positive in tension.}
\label{tab:drift_rates}
\begin{tabular}{lccc}
\toprule
$T$ [K] & LSCF & L5G5 & GDC \\
\midrule
300 & $-6.6\pm1.3$ & $-6.0\pm1.6$ & $-4.5\pm2.3$ \\
500 & $-8.0\pm1.4$ & $-3.5\pm1.7$ & $-6.2\pm2.1$ \\
700 & $-5.4\pm1.3$ & $-9.3\pm1.7$ & $-1.3\pm2.1$ \\
900 & $-2.0\pm1.3$ & $+2.7\pm1.8$ & $+3.5\pm2.2$ \\
1100 & $+15.3\pm1.2$ & $+7.5\pm1.8$ & $+8.2\pm2.1$ \\
\bottomrule
\end{tabular}
\end{table}

The rate is negative at the lower temperatures in the three structures and becomes positive at $1100$~K in LSCF and from $900$~K in L5G5 and GDC. A fit without drift should then lie below DHR where the rate is negative and above it where the rate is positive, and MVLS does so in the bulk modulus of Fig.~4 of the main text in $12$ of the $15$ cases. The three exceptions are LSCF and L5G5 at $900$~K and L5G5 at $1100$~K. The rate lies within two standard deviations of zero in the first two, as it does in GDC at $300$ and $700$~K, and in L5G5 at $1100$~K MVLS lies within two standard deviations of DHR.

Table~\ref{tab:mi_rates} lists the rates $m_K$ and $m_G$ of Eq.~(8) of the main text. Since $M\vec{I}$ has the form of a stress quadratic in the strain (Section~S2.1), these rates carry both the change of the stiffness with the time since the strain was applied and part of the curvature of the stress--strain response, and they are read as a phenomenological correction. Read as a relaxation, the rate $m_K$ of LSCF at $1100$~K would remove the whole bulk modulus of Fig.~4 of the main text within the $10$~ns window, and positive rates would make the structures stiffen with time. A curvature that changes with temperature may explain the positive values and the changes of sign in the table.

\begin{table}[h]
\centering
\caption{Rates $m_K$ and $m_G$ of the strain-history term of DHR, in GPa\,ns$^{-1}$, with their posterior standard deviations.}
\label{tab:mi_rates}
\small
\setlength{\tabcolsep}{4pt}
\begin{tabular}{lcccccc}
\toprule
 & \multicolumn{2}{c}{LSCF} & \multicolumn{2}{c}{L5G5} & \multicolumn{2}{c}{GDC} \\
$T$ [K] & $m_K$ & $m_G$ & $m_K$ & $m_G$ & $m_K$ & $m_G$ \\
\midrule
300 & $-3.39\pm0.37$ & $-0.77\pm0.12$ & $-0.94\pm0.46$ & $-0.70\pm0.15$ & $-0.56\pm0.68$ & $+0.84\pm0.20$ \\
500 & $+0.42\pm0.46$ & $+0.05\pm0.15$ & $-3.29\pm0.66$ & $-0.07\pm0.20$ & $+1.97\pm0.99$ & $-1.90\pm0.24$ \\
700 & $+0.55\pm0.55$ & $-0.50\pm0.17$ & $+2.93\pm0.62$ & $-0.56\pm0.21$ & $-4.89\pm0.97$ & $-0.43\pm0.25$ \\
900 & $+0.61\pm0.53$ & $+0.03\pm0.19$ & $-2.60\pm0.86$ & $-0.78\pm0.26$ & $+0.50\pm1.06$ & $+0.65\pm0.28$ \\
1100 & $-4.98\pm1.16$ & $-0.90\pm0.18$ & $-0.50\pm1.02$ & $-0.74\pm0.23$ & $-2.07\pm1.61$ & $-0.52\pm0.28$ \\
\bottomrule
\end{tabular}
\end{table}

\section{Elastic modulus against porosity}\label{sec:E_phi}

\begin{figure}[H]
  \centering
  \includegraphics[width=0.6\textwidth]{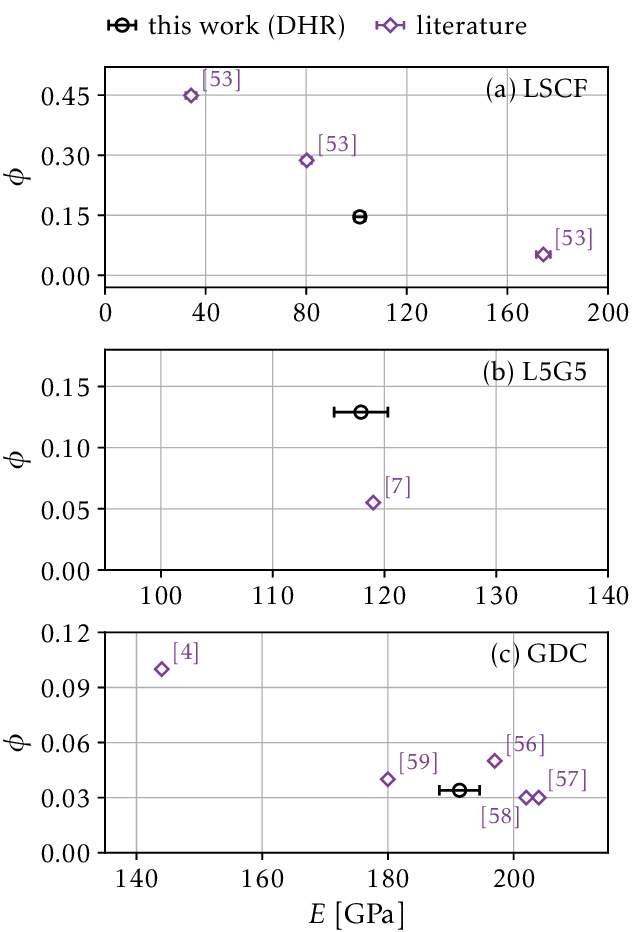}
  \caption{Porosity $\phi$ against the elastic modulus $E$ at $300$~K of (a) LSCF, (b) L5G5 and (c) GDC. The values of this work are the Voigt--Reuss--Hill $E$ of DHR at the hydrogen-probe porosity, with one standard deviation of the fit. The literature values are the measurements of Table~4 of the main text that report a porosity, labelled with their reference numbers in the main text.}
  \label{fig:E_phi}
\end{figure}

Figure~\ref{fig:E_phi} depicts the elastic modulus of DHR at $300$~K and the porosity of each structure next to the measured values of Table~4 of the main text that report a porosity.

\printbibliography